\documentclass[sort&compress,preprint,11pt,fleqn]{elsarticle}
\usepackage{graphicx,xcolor,amsmath,amssymb,amsthm,eufrak,physics,fullpage,tabularx,array}
\usepackage[hidelinks,colorlinks=true,linkcolor=blue,citecolor=blue,urlcolor=blue]{hyperref}
\usepackage[UKenglish]{babel}

\newcommand{\eq}[2]{\begin{gather}#2  \label{#1} \end{gather}}
\newcommand{\nn}{\nonumber\\}

\newcolumntype{L}{>{\raggedright\arraybackslash}X}
\newcolumntype{C}{>{\centering\arraybackslash}X}
\newcolumntype{R}{>{\raggedleft\arraybackslash}X}

\journal{arXiv.org}

\begin{document}

\begin{frontmatter}

\title{\textbf{Quantum convection}} 

\author{\textbf{A. Barletta}} 

\address{Department of Industrial Engineering, Alma Mater Studiorum Università di Bologna,\\
         Viale Risorgimento 2, Bologna 40136, Italy}

\begin{abstract}
\noindent{}A model of quantum particles in a classical flow field is proposed. The quantum particles are considered as non-relativistic, so that Schr\"odinger's equation is employed including an advection term that aims to model their interaction with a classical velocity field. The theoretical scheme serves to describe quantum motion driven by an underlying fluid. Convection-diffusion is usually approached as an entirely classical process. The scheme suggested in this paper is a novel view on a widely investigated class of diffusion processes, where the quantum behaviour underpins departures from the classical description. A fairly simple example regarding quantum convection in a plane Couette flow is examined in details.
\end{abstract}


\end{frontmatter}

\section{Introduction}
The rapid development of quantum technologies is opening new possibilities for investigating complex physical systems and computationally demanding engineering problems. Recent advances in quantum information theory, quantum computing, and their potential applications to fluid dynamics are widespread in the recent literature. In particular, many authors analysed quantum simulation, variational quantum algorithms, quantum information processing, and emerging approaches to solving nonlinear fluid dynamics equations. The potential advantages, current limitations, and future perspectives of quantum-assisted computational fluid dynamics have been recently surveyed \cite{fauseweh2024, kudelic2024, morsch2025, li2025, wang2025}. These contributions represent important developments in the transition from theoretical proposals towards more sophisticated
quantum-assisted computational fluid dynamics methods. For example, in a recent paper \cite{Pfeffer2025SpectralQuantum}, a spectral quantum algorithm for scalar mixing has been developed by solving the advection-diffusion equation within a quantum computational fluid dynamics framework. Exact decompositions of the advection and diffusion operators into elementary quantum gates are derived in spectral space.

The interplay between quantum mechanics and fluid dynamics goes beyond the domain of quantum information and computation. The hydrodynamic formulation of quantum mechanics, originally introduced by Madelung \cite{madelung1927quantum}, provides a natural bridge between quantum dynamics and fluid transport theory. The resulting equations of quantum mechanics consist of a continuity equation coupled to an Euler-like momentum equation containing the quantum potential \cite{Holland1993,Sanz2012}. Along this line, \citet{heifetz2021zero} extended the Madelung fluid formulation to include the interaction of a charged particle with an external electromagnetic field.  A parallel area of research is devoted to the interplay of fluid flow with the quantum evolution of diffusing particles \cite{coquinot2024, coquinot2025}. These authors investigated collective modes and quantum effects in two-dimensional nanoscale channels, highlighting the importance of coupling between fluid fluctuations and electronic properties of confining materials, with reference also to momentum transfer from a liquid to another liquid separated by a solid layer.

Quantum physics offers new perspectives in microfluidics and nanofluidics by revealing mechanisms through which electronic excitations and quantum fluctuations are influenced by fluid flow. An intriguing framework arises when quantum particles are considered as immersed in an externally prescribed classical velocity field obtained, for example, from a solution of the Navier-Stokes equations. In such a setting, the quantum evolution may be described by a convective Schr\"odinger equation. Generally speaking, the Schrödinger equation constitutes a hybrid description in which the particle is treated quantum-mechanically through its wavefunction, while its interaction with the environment is represented by a prescribed classical potential. Quantum uncertainty therefore coexists with the deterministic evolution of the external force field described by the potential. Within this theoretical scenario, a convective Schr\"odinger equation includes also the action of an external flow field, treated as classical and deterministic, on the quantum particle wave equation. 
The aim of this paper is to focus on this idea and to emphasise its consequences.

The paper is organised as follows. Section~\ref{Sec2} provides a short description of the  Schr\"odinger equation, its statistical interpretation, its extension to the coupling with a classical velocity field. A view of the convective Schr\"odinger equation as a possible background for a quantum diffusion process in an underlying fluid flow is also suggested. Section~\ref{Sec3} offers a description of the stationary states as the eigenstates of the convected Hamiltonian showing that the convected Hamiltonian and the Hamiltonian of the quantum particle, in general, do not commute. Section~\ref{Sec4} contains an example of quantum evolution in an underlying fluid flow described by a classical velocity field: the quantum dynamics driven by the plane Couette flow in a parallel channel. Finally, Section~\ref{Sec5} contains concluding remarks and an outlook to possible future developments of the present study.

\section{Quantum evolution}\label{Sec2}
Let us consider the quantum evolution as described by the Schr\"odinger equation \cite{Sakurai_Napolitano_2020},
\eq{1}{
i \hbar \pdv{\psi}{t} = \hat{H} \psi.
}
Here, $i$ is the imaginary unit, $\hbar$ is the reduced Planck's constant, $\psi(\vec{x}, t)$ is the wave function, with $\vec{x}$ the position and $t$ the time, while $\hat{H}$ is the Hamiltonian operator,
\eq{2}{
\hat{H} = - \frac{\hbar^2}{2m} \laplacian + V(\vec{x}) .
}
Function $V(\vec{x})$ is a time-independent classical potential affecting the quantum evolution. As is well-known \cite{Sakurai_Napolitano_2020}, the statistical meaning of the complex-valued wave function $\psi$ is defined through its square modulus, representing the probability density. In fact,
\eq{3}{
|\psi(\vec{x}, t)|^2 \, \dd^3 x,
}
is the probability of finding a particle within the infinitesimal volume $\dd^3 x$ around position $\vec{x}$ at time $t$. 

\subsection{Quantum dynamics in a classical velocity field}
Departure from the conventional scheme underlying \eqref{1}-\eqref{3} occurs when the quantum particle is also transported by a classical fluid having a velocity field $\vec{u}(\vec{x},t)$. In this case, the time derivative $\partial/\partial t$ on the left hand side of \eqref{1} is to be replaced by a substantial time derivative,
\eq{4}{
\pdv{}{t} + u_j\, \pdv{}{x_j} ,
}
where Einstein's notation for implicit sum over repeated indices is used. With such a replacement, \eqref{1} and \eqref{2} are generalised to
\eq{5}{
i \hbar \qty( \pdv{\psi}{t} + u_j\, \pdv{\psi}{x_j} ) = - \frac{\hbar^2}{2m} \laplacian\psi + V(\vec{x})\, \psi .
}
Equation \eqref{5} is Schr\"odinger's equation with an extra advection term that models the coupling with the classical velocity field $\vec{u}(\vec{x},t)$. Under the assumption of incompressible flow, the velocity is a solution of the Navier-Stokes equation \cite{landau1987fluid}
\eq{6}{
\pdv{u_k}{t} + u_j\, \pdv{u_k}{x_j} = - \frac{1}{\rho}\, \pdv{\Pi}{x_k} + \nu\, \laplacian u_k ,
}
together with the local mass balance equation, expressed as a zero divergence constraint,
\eq{7}{
\pdv{u_j}{x_j} = 0 ,
}
where $\rho$ is the fluid density, $\Pi$ is the pressure field and $\nu$ is the fluid kinematic viscosity. Both $\rho$ and $\nu$ are considered as constants.

The implicit assumption behind the model equations \eqref{5}-\eqref{7} is that the classical velocity field influences the quantum evolution, but the velocity field is not affected by the driven quantum particle. Thus, a framework of forced convection \cite{landau1987fluid} is supposed to occur where the velocity field can be determined a-priori from \eqref{6} and \eqref{7}. As a second step, the evaluated velocity field is used within \eqref{5} to determine the wave function.

We also invoke the hypothesis that the quantum particles are so dilute within the fluid that their mutual interactions and correlations can be neglected so that the whole ensemble of quantum particles is in the pure state defined by the wave function $\psi$. Furthermore, $\psi$ defines entirely the statistical behaviour of the particle through the probability density 
\eq{8}{
\mathcal{P}(\vec{x}, t) = |\psi(\vec{x}, t)|^2 .
}
We emphasise that a conservation law for the probability density still holds though involving an advection term, as expected,
\eq{8new}{
\pdv{\mathcal{P}}{t} + u_j\, \pdv{\mathcal{P}}{x_j} + \pdv{\mathcal{J}_j}{x_j} = 0 , \nn \qfor \mathcal{J}_j = \frac{\hbar}{2 m i} \qty(\psi^* \, \pdv{\psi}{x_j} - \psi \, \pdv{\psi^*}{x_j}) ,
}
where $\psi^*$ denotes the complex conjugate of $\psi$, and $\vec{\mathcal{J}}$ is the probability flux. The conservation law \eqref{8new} generalises the well-known result of quantum mechanics \cite{Sakurai_Napolitano_2020}. A proof of \eqref{8new} is provided in Appendix~\ref{Appendix}.

By a suitable rescaling, the probability density $\mathcal{P}(\vec{x}, t)$ yields the concentration of the diffusing particles, following the similar construction employed in the classical theory of mass diffusion. For better clarity, a tiny survey devoted to the essentials of the classical mass diffusion theory is provided in the forthcoming Section~\ref{cladiff}.

\subsection{A brief interlude on the classical theory of diffusion}\label{cladiff}
A basis for the classical theory of mass diffusion in fluids is grounded, at a microscopic scale, on the idea that each diffusing particle undergoes a stochastic process \cite{nelson1967dynamical}. Such a process can be described as a random walk modelled through the theory of Brownian motion. The classical dynamics is expressed by the Langevin equation \cite{pomeau2017langevin}. The latter equation embodies the physical features for the statistics of the molecular random walk and, in particular, of the probability density for the particle position $\vec{x}$ at time $t$, namely $\mathcal{P}_c(\vec{x}, t)$, where the subscript $c$ highlights the classical character of this quantity as opposed to the quantum nature of the definition \eqref{8}. The partial differential equation satisfied by the probability density is the master equation (for a detailed derivation, see for instance Appendix A of \citet{barletta2025open}),
\eq{9}{
\pdv{\mathcal{P}_c}{t} = \mathcal{D}\, \laplacian{\mathcal{P}_c},
}
where $\mathcal{D}$ is the mass diffusivity. As pointed out in \citet{barletta2025open}, if $\mathcal{M}$ is the total mass of the solute species diffusing in the binary mixture, then $C(\vec{x}, t) = \mathcal{M}\,\mathcal{P}_c(\vec{x}, t)$ yields the concentration of the solute and \eqref{9} yields the local mass diffusion equation,
\eq{10}{
\pdv{C}{t} = \mathcal{D}\, \laplacian{C}.
}
This equation describes the classical mass diffusion of the solute species in a fluid binary mixture. If mass diffusion is also driven by the velocity field $\vec{u}(\vec{x},t)$ of the binary mixture, then the time derivative on the left hand side is to be replaced with the substantial derivative, so that \eqref{9} and \eqref{10} are generalised to
\eq{11}{
\pdv{\mathcal{P}_c}{t} + u_j\, \pdv{\mathcal{P}_c}{x_j} = \mathcal{D}\, \laplacian{\mathcal{P}_c} ,\nn
\pdv{C}{t} + u_j\, \pdv{C}{x_j} = \mathcal{D}\, \laplacian{C}.
}

\subsection{A quantum diffusion process}
The description highlighted in Section~\ref{cladiff} regarding the link between classical probability distribution and concentration distribution $C(\vec{x},t)$ can be extended to the quantum version of the probability density, with no substantial change. However, the choice to describe the beam of diffusing quantum particles by a pure state, {\em i.e.} by a $\psi(\vec{x}, t)$, is not a general choice. Indeed, the beam is likely to be described through the density operator, $\hat\varrho$, rather than by the pure wave function $\psi(\vec{x}, t)$. If we adopt the bra-ket formalism \cite{Sakurai_Napolitano_2020} this means that, instead of the pure state $\ket{\psi}$, the quantum particle is in a mixed state described by the operator,
\eq{12}{
\hat\varrho = \sum_{\alpha} c_{\alpha} \ket{\psi_{\alpha}}\bra{\psi_{\alpha}},
}
where $\ket{\psi_{\alpha}}$ are pure states and $c_{\alpha}$ are real-valued weight coefficients. A detailed account of the density operator formalism can be found, for instance, in Section 3.4.2 of \citet{Sakurai_Napolitano_2020}. Given that the assumption of a pure state is not the most general one, we will nonetheless restrict our present analysis to that case in order to limit the mathematical complexity and define a model devoted to exploit the underlying physical scenario as clearly as possible. 

\section{Stationary quantum states}\label{Sec3}
It is well known that stationary states in quantum mechanics are defined by the eigenstates of the Hamiltonian operator $\hat{H}$ \cite{Sakurai_Napolitano_2020}. Indeed, the stationary states are not given by time-independent wave functions, as expected from their denomination, but by a $\psi(\vec{x},t)$ such that the dependence on $t$ is through a phase factor, $\exp(-i E t/\hbar)$, where $E$ is the energy eigenvalue. One can easily deduce this elementary result as a consequence of \eqref{1}.
Actually, such a time-dependent exponential factor cancels out whenever the stationary state wave function is used to evaluate the expectation value of any observable $A$, $\bra{\psi} \hat{A} \ket{\psi}$, where $\hat{A}$ is the Hermitian operator associated with the observable $A$. The central role played by the energy eigenstates makes the Hamiltonian eigenvalue equation a pivotal equation for the analysis of quantum systems, usually named time-independent Schr\"odinger equation \cite{Sakurai_Napolitano_2020}, 
\eq{13}{
\hat{H} \ket{E} = E \ket{E} ,
}
where $\ket{E}$ are the eigenstates of $\hat{H}$ with eigenvalue $E$.

\subsection{The influence of the classical velocity field}
If the quantum particles evolve under the action of a classical velocity field, then the coincidence of stationary states and energy eigenstates, namely the $\hat{H}$ eigenstates, is broken. This is quite evident on rewriting \eqref{6} in a Dirac notation as
\eq{14}{
i \hbar \, \pdv{}{t} \ket{\psi} = \big(\hat{H} +  u_j\, \hat{p}_j \big) \ket{\psi} ,
}
where $\hat{p}_j$ is the Hermitian operator associated with the $j$th component of the particle momentum. Such an operator in a $\vec{x}$--space representation is given by \cite{Sakurai_Napolitano_2020}
\eq{15}{
\hat{p}_j = \frac{\hbar}{i}\, \pdv{}{x_j} .
}
Equation \eqref{14} can be reformulated by introducing the convected Hamiltonian operator
\eq{16}{
\hat{\Lambda} = \hat{H} +  u_j\, \hat{p}_j ,
}
namely,
\eq{17}{
i \hbar \, \pdv{}{t} \ket{\psi} = \hat{\Lambda} \ket{\psi} .
}
Such an operator is Hermitian and its eigenvalue equation is 
\eq{18}{
\hat{\Lambda} \ket{\lambda} = \lambda \ket{\lambda} ,
}
where $\lambda$ are the eigenvalues of $\hat{\Lambda}$ and $\ket{\lambda}$ the eigenstates. Let us assume that the classical velocity field is time-independent, $u_j = u_j(\vec{x})$. We can easily conclude that the stationary states are to be identified with the eigenstates $\ket{\lambda}$. Such states depend on time just through a phase factor, $\exp(-i \lambda\, t/\hbar)$, much like as it happens for the energy eigenstates. The eigenstates $\ket{\lambda}$ are such that the expectation value of any observable $A$, $\bra{\lambda} \hat{A} \ket{\lambda}$, does not depend on $t$. It is also evident that, with a vanishing velocity field $u_j$, $\hat{\Lambda} = \hat{H}$ and the stationary states are the energy eigenstates. 

The identification of the stationary states with the energy eigenstates holds true whenever $\hat{H}$ and $\hat\Lambda$, although different, commute. In fact, if
\eq{19}{
[\hat{H}, \hat{\Lambda} ] = 0 ,
}
there exists a common basis of eigenstates for the Hilbert space of quantum states \cite{Sakurai_Napolitano_2020}. A simple, though not trivial, case where \eqref{19} is verified is for a velocity field $u_j(\vec{x})$ and a potential $V(\vec{x})$ which are uniform, {\em i.e.} $\vec{x}$-independent. Then, $[\hat{H}, \hat{p}_j ] = [\hat{p}^2/(2m), \hat{p}_j ] = 0$, so that also $[\hat{H}, \hat{\Lambda} ] = 0$.

On the other hand, a simple example where a common basis of eigenstates for $\hat{H}$ and $\hat\Lambda$ does not exist is when the velocity field $u_j$ is uniform, but the potential $V$ is not. In fact, one has
\eq{20}{
[\hat{H}, \hat{\Lambda} ] = i \hbar \, u_j\, \pdv{V}{x_j} .
}
For the commutator to be nonzero, the uniform velocity and the potential gradient must not be perpendicular or, equivalently, there must be a change in the potential $V$ along the direction of the uniform flow.

Our conclusion is that there exists a modified time-independent Schr\"odinger equation, when the quantum evolution occurs in the presence of a classical velocity field, given by
\eq{21}{
\big(\hat{H} +  u_j\, \hat{p}_j \big) \ket{\psi} = \lambda \ket{\psi} ,
}
where $\lambda$ is the convected energy of the quantum particle, namely the eigenvalue of $\hat{\Lambda}$.

\section{Couette flow in a plane channel driving the quantum dynamics}\label{Sec4}
\begin{figure*}
\centering
\includegraphics[width=0.7\textwidth]{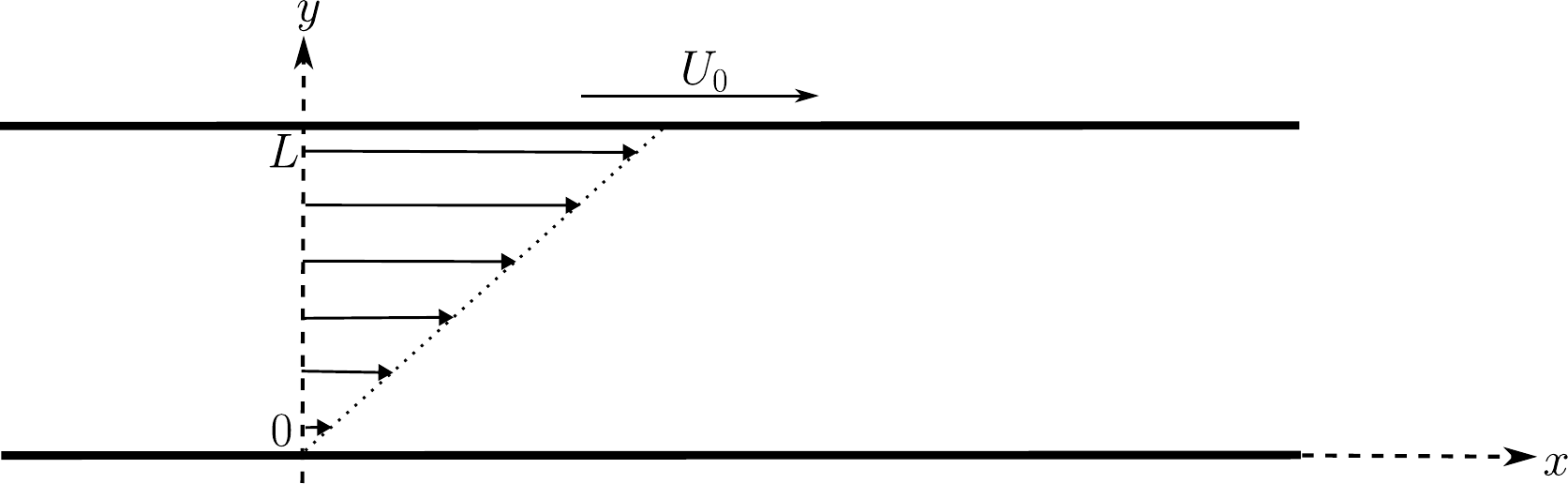}
\caption{\label{fig1}A sketch of the Couette flow in a plane channel}
\end{figure*}

A simple example of quantum convection is provided by considering the Couette flow between a pair of parallel solid walls kept at a constant velocity difference $U_0$ and with a channel width $L$ (see Fig.~\ref{fig1}). As is well-known, a steady-state solution of \eqref{6} satisfying the no-slip conditions at the boundary planes, with $\vec{u} = \qty(u(y), 0, 0)$ and $\partial \Pi/\partial x_j = 0$, is the plane Couette flow \cite{landau1987fluid},
\eq{22}{
u(y) = \frac{U_0}{L}\, y .
}

We assume a two-dimensional description in the $(x,y)$ plane. According to a $\vec{x}$--space representation, \eqref{21} can be written as
\eq{23}{
 - \frac{\hbar^2}{2m} \qty(\pdv[2]{\Psi}{x}+\pdv[2]{\Psi}{y}) + V(x,y)\, \Psi \hspace{2cm}\nn\hspace{2cm}
-\,i\, \frac{\hbar U_0}{L} \,y\, \pdv{\Psi}{x} = \lambda\, \Psi ,
}
where $\psi(x,y,t) = \Psi(x,y) \, \exp(-i \lambda\, t/\hbar)$.
The potential $V(x,y)$ describes the confinement of the quantum particle within the channel. In other words, the appropriate model is a free particle in an infinite potential well,
\eq{24}{
V(x,y) =
\begin{cases}
0 \qc 0 < y < L ,\ x \in \mathbb{R}\\
\infty   \qc y \le 0 \qand y \ge L  ,\ x \in \mathbb{R}
\end{cases}
}
where $\mathbb{R}$ is the set of real numbers. Thus, one can confine the solution of \eqref{23} to the strip $0 < y < L$, where \eqref{23} can be rewritten as
\eq{25}{
 - \frac{\hbar^2}{2m} \qty(\pdv[2]{\Psi}{x}+\pdv[2]{\Psi}{y}) - i\, \frac{\hbar U_0}{L} \,y\, \pdv{\Psi}{x} = \lambda\, \Psi ,
}
subject to the Dirichlet boundary conditions
\eq{26}{
\Psi(x, 0) = 0 = \Psi(x,L).
}
The dependence on $x$ is encompassed by the separation of variables $\Psi(x,y) = \Phi(y) \, e^{i k x}$, where $k \in \mathbb{R}$ is the wave number. Then, one can rewrite \eqref{25} and \eqref{26} as
\eq{27}{
 \frac{\hbar^2}{2m}\, \Phi''(y) + \qty( \lambda - \frac{\hbar^2 k^2}{2m} - \frac{\hbar k U_0}{L} \,y )\, \Phi(y) = 0, \nn
\Phi(0) = 0 = \Phi(L) ,
}
where the primes denote derivation of a function with respect to its argument. 

We can reformulate the eigenvalue problem \eqref{27} by employing dimensionless variables, namely
\eq{28}{
\eta = \frac{y}{L} \qc \varepsilon = \frac{2 m L^2 \lambda}{\hbar^2} - k^2L^2 \qc R = \frac{2 m k U_0 L^2}{\hbar}, \nn \varphi(\eta) =  \sqrt{L} \;\Phi(y) .
}
Equation~\eqref{27} can be rewritten as
\eq{29}{
 \varphi''(\eta) + \qty( \varepsilon - R \,\eta )\, \varphi(\eta) = 0, \nn
\varphi(0) = 0 = \varphi(1) .
}
One may recognise that \eqref{29} is endowed with a symmetry: if $\varphi(\eta)$ is a solution corresponding to given $\varepsilon$ and $R$, also $\tilde\varphi(\tilde\eta)$ is a solution corresponding to $\tilde\varepsilon$ and $\tilde{R}$, where
\eq{29new}{
\tilde\varphi(\tilde{\eta}) = \varphi(1-\eta) \qc \tilde\varepsilon = \varepsilon - R \qc \tilde{R} = - R.
}
The eigenfunctions $\varphi(\eta)$ can be expressed in terms of Airy functions \cite{abramowitz1965handbook} of the first kind, $Ai$, and of the second kind, $Bi$,
\eq{30}{
\varphi(\eta) = \frac{1}{N} \bigg[ Bi\bigg(-\frac{\varepsilon }{R^{2/3}}\bigg) Ai\!\left(\frac{R \eta -\varepsilon }{R^{2/3}}\right) \hspace{2cm}\nn\hspace{2cm} 
-\, Ai\bigg(-\frac{\varepsilon }{R^{2/3}}\bigg) Bi\!\left(\frac{R \eta -\varepsilon }{R^{2/3}}\right) \bigg],
}
where $N$ is the normalisation constant defined so that
\eq{31}{
\int_0^L [\Phi(y)]^2 \, \dd y = \int_0^1 [\varphi(\eta)]^2 \, \dd \eta = 1  .
}
Here, we do not write the analytical expression of $N$ for the sake of brevity. We emphasise that the general prescription would require the stationary state, described by
\eq{32}{
\psi(x,y,t) = \Phi(y) \, e^{i (k x - \lambda\, t/\hbar)} ,
}
to be square-integrable over $(x,y)$, with $x \in \mathbb{R}$ and $y \in [0,L]$. However, as $|\psi(x,y,t)|^2 = [\Phi(y)]^2$ is independent of $x$, as a consequence of \eqref{32}, one imposes the normalisation constraint only over $y \in [0,L]$, being intended that the probability density in the $x$ direction is uniform, exactly has it happens for the energy eigenstates of a free particle \cite{Sakurai_Napolitano_2020}.

\subsection{Eigenvalues and eigenfunctions}
Function $\varphi(\eta)$ satisfies the boundary condition $\varphi(0)=0$. On the other hand, the boundary condition $\varphi(1)=0$ is used to determine the discrete sequence of eigenvalues $\varepsilon_n$, with $n = 1, 2, 3,\ \ldots\ ,$ for any given $R$.

\begin{table*}
\centering
\begin{tabularx}{1\textwidth}{CCCCCCC}
$n$ & $R=0$   & $R=0.1$ & $R=1$   & $R=10$  & $R=100$ & $R=1000$\\
\hline
1   & 9.86960 & 9.91959 & 10.3685 & 14.7601 & 50.4352 & 233.811 \\
2   & 39.4784 & 39.5284 & 39.9787 & 44.5109 & 91.2948 & 408.795 \\
3   & 88.8264 & 88.8764 & 89.3266 & 93.8459 & 140.695 & 552.056 \\
4   & 157.914 & 157.964 & 158.414 & 162.926 & 209.104 & 678.679 \\
5   & 246.740 & 246.790 & 247.240 & 251.748 & 297.534 & 794.738 \\
\hline
\end{tabularx}
\caption{\label{tab1} The lowest 5 eigenvalues $\varepsilon_n$, for Couette flow with prescribed $R$.}
\end{table*}

In other words, the eigenvalues $\varepsilon_n$ are obtained as the roots of
\eq{33}{
Bi\bigg(-\frac{\varepsilon }{R^{2/3}}\bigg) Ai\!\left(\frac{R -\varepsilon }{R^{2/3}}\right)
\hspace{2cm}\nn\hspace{2cm}
-\, Ai\bigg(-\frac{\varepsilon }{R^{2/3}}\bigg) Bi\!\left(\frac{R -\varepsilon }{R^{2/3}}\right) = 0,
}
for a given $R$. 

The determination of the eigenvalues is simple in the case where $R=0$, as \eqref{29} and \eqref{31} are solved by
\eq{34}{
\varphi_n (\eta) = \sqrt{2}\,\sin(n \pi \eta), \qfor \varepsilon_n = n^2\pi^2, \nn n = 1, 2, 3,\ \ldots\ .
}
On the other hand, for $R \ne 0$, the eigenvalues $\varepsilon_n$ can be obtained numerically. Table~\ref{tab1} shows the first 5 eigenvalues obtained with different $R$. The column $R=0$ is obtained from \eqref{34}. We immediately see that the eigenvalues corresponding to $R=0.1$ and $R=1$ are very close to those evaluated for $R=0$. An evident feature shown in Tab.~\ref{tab1} is that, for each $n$, the eigenvalues $\varepsilon_n$ are increasing functions of $R$ over the displayed range $0 \le R \le 1000$. 

On account of the symmetry described in \eqref{29new}, one can discern that \eqref{33} may be solved just for non-negative $R$. In fact, for a fixed $|R|$, the eigenvalues $\varepsilon_n$ for $R = - |R|$ can be obtained from $\varepsilon_n$ evaluated for $R = |R|$ by just subtracting $|R|$, namely 
\eq{35}{
\varepsilon_n(-|R|) = \varepsilon_n(|R|) - |R|.
}
Thus, one can deduce from the data in Table~\ref{tab1} that negative eigenvalues may exist when $R$ is negative with a large enough absolute value. This happens for $R=-100$, with $n=1$ and $2$, and for $R=-1000$, with $n=1$ to $5$. More precisely, the lowest eigenvalue $(n=1)$ becomes negative when $R < -18.9563$.

The utterly important role played by the sign of $R$ and its physical interpretation are discussed in the forthcoming Section~\ref{paraR}.

\begin{figure*}[ht]
\centering
\includegraphics[width=0.42\textwidth]{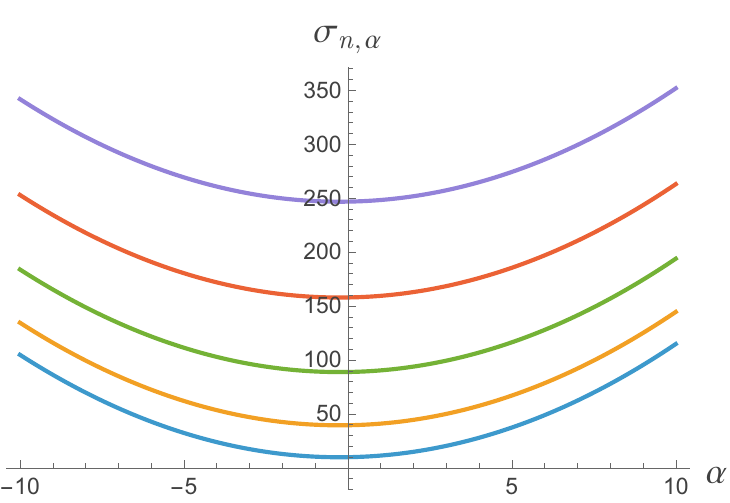}\ {\small (a)}\ \includegraphics[width=0.42\textwidth]{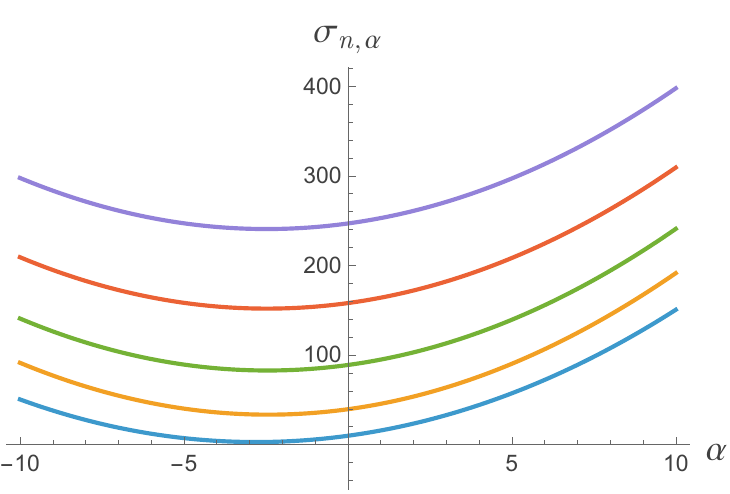}\ {\small (b)}\\\includegraphics[width=0.42\textwidth]{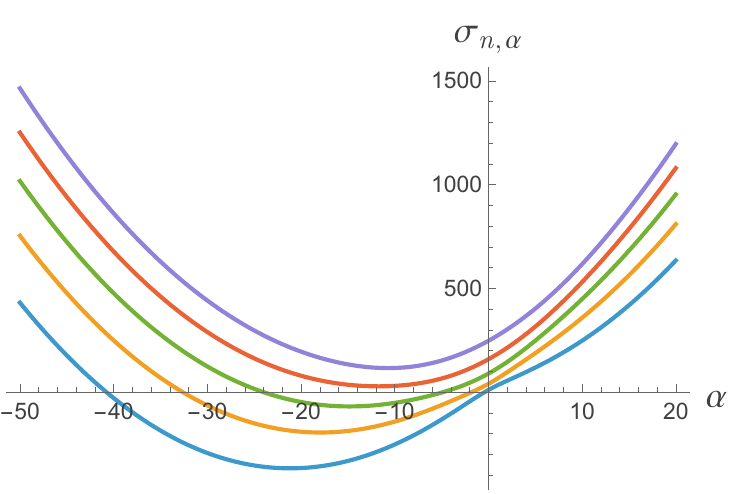}\ {\small (c)}\ \includegraphics[width=0.42\textwidth]{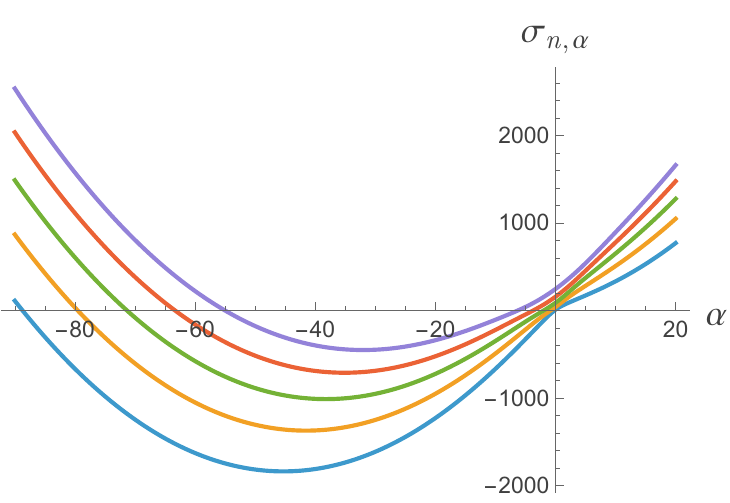}\ {\small (d)}
\caption{\label{fig2}Couette flow: eigenvalues $\sigma_{n,\alpha}$ versus $\alpha$ for $Pe_q = 1$ (a),  $Pe_q = 10$ (b), $Pe_q = 50$ (c) and $Pe_q = 100$ (d). Different curves from blue to violet correspond to $n=1$ to $5$, respectively.} 
\end{figure*}

\begin{figure*}[t]
\centering
\includegraphics[width=0.45\textwidth]{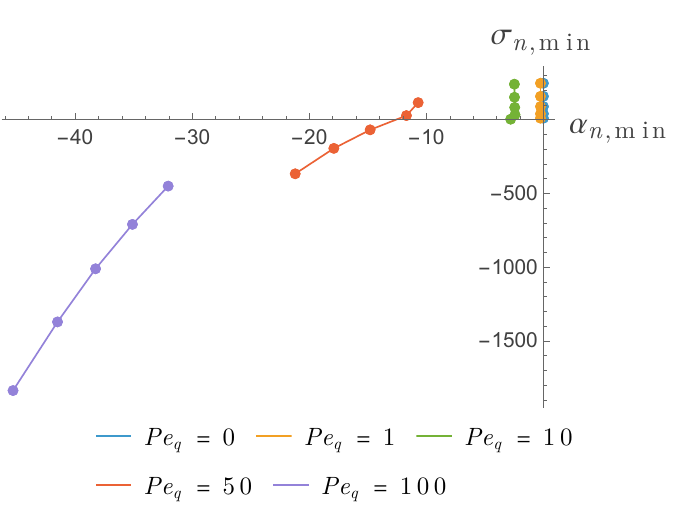}
\caption{\label{fig3}Couette flow: position of the minimal eigenvalues $\sigma_{n,\min}$ versus $\alpha_{n,\min}$ for $Pe_q = 0, 1, 10, 50$ and $100$, with $n=1$ to $5$.} 
\end{figure*}

\begin{figure*}[ht!]
\centering
\includegraphics[width=0.42\textwidth]{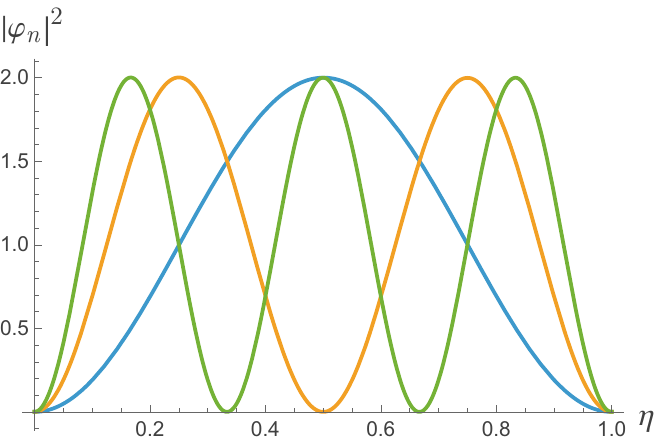}\ {\small (a)}\ \includegraphics[width=0.42\textwidth]{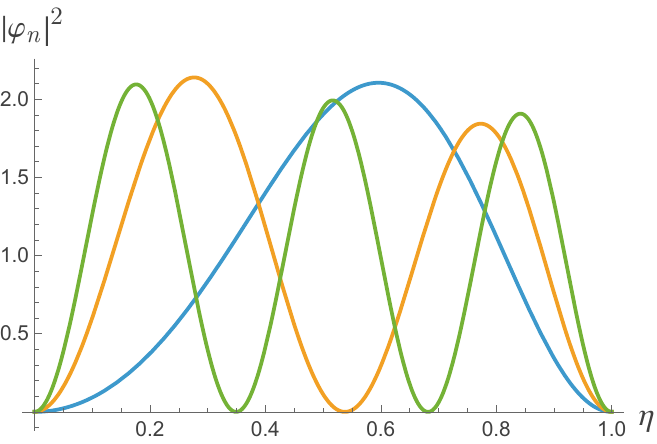}\ {\small (b)}\\\hspace{1mm} \includegraphics[width=0.42\textwidth]{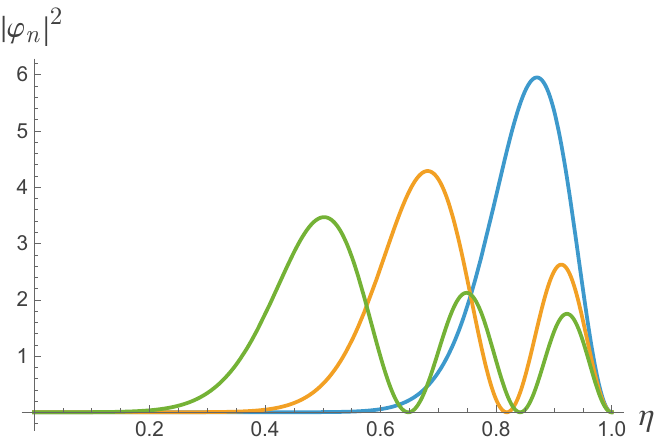}\ {\small (c)}\ \includegraphics[width=0.42\textwidth]{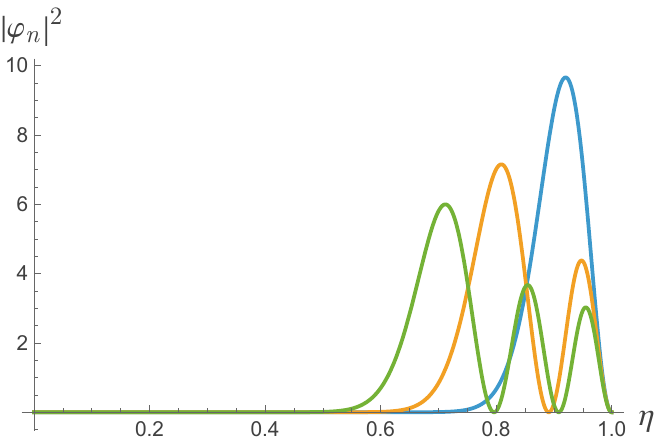}\ {\small (d)}
\caption{\label{fig4}Couette flow: Probability density $|\varphi_n (\eta)|^2$ with $\alpha=\alpha_{n,\min}$ for $Pe_q = 1$ (a),  $Pe_q = 10$ (b), $Pe_q = 50$ (c) and $Pe_q = 100$ (d). Different curves from blue to green correspond to $n=1$ to $3$, respectively.} 
\end{figure*}

\subsection{The parameter $R$}\label{paraR}
It is important to highlight the physical meaning of the parameter $R$. The product $k L$ represents the dimensionless wavenumber along the $x$ direction, with $\hbar k$ the eigenvalue of $\hat{p}_x$. Then, one can write
\eq{36}{
R = \alpha\, Pe_q \qc \qfor \alpha = k L \qc Pe_q = \frac{2 m\, U_0 L}{\hbar} ,
}
where $Pe_q$ can be identified as a quantum P\'eclet number. Indeed, the ratio $\hbar/(2m)$ is a quantum diffusivity coefficient (its SI units are m$^2/$s). Hence, the small or large value of $R$ depends both on the dimensionless wavenumber along $x$ and on the quantum P\'eclet number. The former parameter is proportional to the quantum particle momentum $p_x = k \hbar$ along the $x$ direction, while the latter parameter weighs the rate of the Couette flow along the $x$ direction. It must be pointed out that the stationary states considered so far are eigenstates of the convected Hamiltonian $\hat{\Lambda}$, but they are also eigenstates of the $x$-momentum $\hat{p}_x$, as
\eq{37}{
[\hat{\Lambda}, \hat{p}_x] = 0.
}
On the other hand, the stationary states are not eigenstates of the Hamiltonian $\hat{H}$, as one can infer from the nonzero commutator
\eq{38}{
[\hat{H}, \hat{\Lambda} ] = - i\, \frac{\hbar U_0}{m L}\, \hat{p}_x \hat{p}_y .
}
The eigenvalues $\lambda_{n,\alpha}$ of $\hat\Lambda$ can be expressed by employing \eqref{28}, namely
\eq{39}{
\lambda_{n,\alpha} = \frac{\hbar^2}{2 m L^2} \, \sigma_{n,\alpha} \qc \qfor \sigma_{n,\alpha} = \varepsilon_n + \alpha^2 .
}
As emphasised by the structure of Tab.~\ref{tab1} and \eqref{33}, the eigenvalues $\varepsilon_n$ depend just on $R$. As a consequence, equation \eqref{36} implies that they depend on $\alpha$ whenever we keep $Pe_q$ fixed. In other words, $\sigma_{n,\alpha}$ is a function of the continuous variable $\alpha$, for every prescribed $Pe_q$ and for every positive integer $n$.

The parameter $R$ can be either positive or negative as both $\alpha$ and $Pe_q$ can be positive or negative. What influences the solution of the eigenvalue problem \eqref{29} are not the individual signs of $\alpha$ and $Pe_q$, but just the sign of their product $R = \alpha\, Pe_q$. That is physically evident as it is immaterial whether the Couette flow is oriented to the positive $x$ direction and the $x$ momentum of the quantum particle is positive ($Pe_q > 0$ and $\alpha > 0$), or if the Couette flow is oriented to the negative $x$ direction and the $x$ momentum of the quantum particle is negative ($Pe_q < 0$ and $\alpha < 0$). Just the same reasoning can be extended to cases where $R = \alpha\, Pe_q < 0$. Hereafter, without any loss of generality, we will thus consider $Pe_q > 0$ with negative, zero or positive values of $\alpha$. As $Pe_q > 0$, equations \eqref{35}, \eqref{36} and \eqref{39} imply that
\eq{40}{
\sigma_{n,-\alpha} = \sigma_{n,\alpha} - \alpha\, Pe_q , \qfor \alpha > 0 \qc Pe_q > 0. 
}
As a consequence, with $Pe_q \to 0$, $\sigma_{n,\alpha}$ is an even function of $\alpha$.
Figure~\ref{fig2} shows $\sigma_{n,\alpha}$ versus $\alpha$ with $n=1$ to $5$. Different positive values of $Pe_q$ are considered in the four frames. This figure reveals that, as $Pe_q$ increases above zero, the minimum eigenvalue of the convected Hamiltonian $\hat\Lambda$ corresponds to a negative wavenumber $k$. Furthermore, this minimum eigenvalue undergoes a transition from a positive to a negative value as $Pe_q$ increases. There is indeed a zero-point energy which, for $Pe_q = 0$ or equivalently $R = 0$, is given by $\pi^2$ and corresponds to a zero wavenumber $k$, namely $\alpha=0$. The transition to a zero-point convected energy, which becomes negative and associated with a negative wavenumber, just means that the underlying fluid flow produces a condition equivalent to a bound zero-point energy state. In fact, this condition is typical, in the absence of a flow velocity, for the bound states in a central potential such as the energy levels of the hydrogen atom \cite{Sakurai_Napolitano_2020}. Here, negative convected energy values occur in a region where the potential energy is zero, but a nonzero flow velocity is present. More precisely, the nonzero flow velocity is along the positive $x$ direction, since $Pe_q > 0$, while the quantum particle travels along the negative $x$ axis, $k < 0$. In other words, negative convected energy levels arise in the case of a counterflow with respect to the direction of the quantum particle momentum. 

The position of the minima of $\sigma_{n,\alpha}$ versus $\alpha$, for $n=1$ to $5$ and for prescribed $Pe_q$, are shown in Fig.~\ref{fig3}. The perfectly even case, $Pe_q = 0$, where $\sigma_{n,\alpha} = n^2 \pi^2 + \alpha^2$ on account of \eqref{34}, is reported just for comparison with the case $Pe_q = 1$. Indeed, there is just a barely visible difference between such cases. The occurrence of negative minima and their corresponding $\alpha = \alpha_{n,\min}$ position is displayed for increasingly large values of $Pe_q \ge 50$, showing the migration to smaller and smaller $\alpha_{n,\min}$ and $\sigma_{n,\min}$. A direct evaluation shows that $\sigma_{1,\min}$ becomes negative for $Pe_q > 11.6265$ with $\alpha_{1,\min} < -3.37975$.   

Plots of the minimal convected energy eigenstates with $\alpha=\alpha_{n,\min}$ are displayed in Fig.~\ref{fig4} for increasing $Pe_q = 1, 10, 50, 100$ and $n=1,2,3$. More precisely, the probability density $|\varphi_n|^2$ is plotted versus $\eta$ with prescribed $Pe_q$ and $n$ for the lowest three convected energy levels. If the case $Pe_q = 1$ shows almost symmetric distributions $|\varphi_n(\eta)|^2$ around the midplane $\eta=1/2$, larger values of $Pe_q$ lead to an increasing asymmetry with a relatively larger probability density close to the upper boundary $\eta=1$ where the flow velocity is larger. The least convected energy level, $n=1$, yields a bell-shaped probability density distribution, while higher levels show $n$ local maxima. The gradually increasing localisation of the quantum particle close to $\eta=1$ as $Pe_q$ increases can be explained by the analogy with a non-convected quantum particle within a potential well. For the bound states in the potential well, the region around the potential minimum is where the probability density is larger. However, one must be very careful in developing such an analogy as the term $u_j\, \hat{p}_j$ in \eqref{21} is quite different from a position dependent potential $V$, as the former depends on the particle momentum. For a study of a particle in a classical potential varying linearly with $x$, we refer the reader to the interesting papers by \citet{gibbs1975quantum} and by \citet{bouncing1999} about the quantum bouncing ball. These articles discuss the case of quantum mechanics in a potential $V(x) = C\, x$ with $C$ a positive constant, showing a probability density distribution for the stationary states very similar to what is plotted in Fig.~\ref{fig4}. 

\section{Conclusions}\label{Sec5}
The features of a quantum convection model have been described. The basis is the Schr\"odinger equation with a substantial time derivative instead of the partial time derivative. Such a model is meant to describe the evolution of a wavepacket interacting not only with a classical potential $V$, but also with a classical fluid velocity field $\vec{u}$. The motivation of this modified quantum model is in the possible applications of quantum effects in the micro and nano scale fluidics, where diffusion processes might be influenced by significant departures from the classical molecular dynamics.
The effects of such a modification of the usual Schr\"odinger equation is in the characterisation of the stationary states. If the usual Schr\"odinger equation identifies the stationary states with the eigenstates of the Hamiltonian operator, $\hat{H}$, the proposed convection model associates the stationary states with the eigenstates of the convected Hamiltonian, $\hat{\Lambda}$, which in general does not commute with $\hat{H}$. 

An extensive analysis of the stationary states for the quantum convection model has been carried out for the steady Couette flow in a plane parallel channel, under conditions of infinite potential barriers at the channel walls. It is shown that a sensible governing parameter is the quantum P\'eclet number, $Pe_q$, proportional to the upper wall velocity. The dimensionless eigenvalues of the convected Hamiltonian, $\sigma_{n,\alpha}$, are also determined by the dimensionless streamwise wavenumber, $\alpha$. An interesting feature is that, for every prescribed $Pe_q > 0$, there exists a ground state where $\sigma_{1,\alpha}$ has a minimum corresponding to a counterflow regime with $\alpha<0$. This ground state may show up negative values of $\sigma_{1,\alpha}$ when $Pe_q > 11.6265$. The probability density for the position of the quantum particle in the ground state becomes more and more asymmetric with respect to the midplane of the channel as $Pe_q$ increases above $0$, displaying a maximum that migrates nearer and nearer to the moving upper wall.

The study carried out in this paper can be definitely extended to other flow regimes of the underlying fluid. An interesting future challenge is also the achievement of a density operator formulation of the quantum diffusion in a fluid, where the statistical behaviour of an ensemble of diffusing quantum particles is fully described.

\section*{Acknowledgements}
This work was financially supported by Alma Mater Studiorum Universit\`a di Bologna,
grant number RFO-2026.



\begin{thebibliography}{20}
\expandafter\ifx\csname natexlab\endcsname\relax\def\natexlab#1{#1}\fi
\providecommand{\bibinfo}[2]{#2}
\ifx\xfnm\relax \def\xfnm[#1]{\unskip,\space#1}\fi
\bibitem[{Fauseweh(2024)}]{fauseweh2024}
\bibinfo{author}{B.~Fauseweh},
\newblock \bibinfo{title}{Quantum many-body simulations on digital quantum
  computers: State-of-the-art and future challenges},
\newblock \bibinfo{journal}{Nature Communications} \bibinfo{volume}{15}
  (\bibinfo{year}{2024}) \bibinfo{pages}{2123}.
\bibitem[{Kudeli{\'c}(2024)}]{kudelic2024}
\bibinfo{author}{R.~Kudeli{\'c}},
\newblock \bibinfo{title}{On the theory of quantum and towards practical
  computation: A review},
\newblock \bibinfo{journal}{Journal of Computational Science}
  \bibinfo{volume}{83} (\bibinfo{year}{2024}) \bibinfo{pages}{102454}.
\bibitem[{Morsch et~al.(2025)Morsch, Palma, and Rossini}]{morsch2025}
\bibinfo{author}{O.~Morsch}, \bibinfo{author}{G.~M. Palma},
  \bibinfo{author}{D.~Rossini},
\newblock \bibinfo{title}{Quantum simulations of complex systems},
\newblock \bibinfo{journal}{La Rivista del Nuovo Cimento} \bibinfo{volume}{48}
  (\bibinfo{year}{2025}) \bibinfo{pages}{275--313}.
\bibitem[{Li et~al.(2025)Li, Yin, Wiebe, Chun, Schenter, Cheung, and
  Muelmenstaedt}]{li2025}
\bibinfo{author}{X.~Li}, \bibinfo{author}{X.~Yin}, \bibinfo{author}{N.~O.
  Wiebe}, \bibinfo{author}{J.~Chun}, \bibinfo{author}{G.~K. Schenter},
  \bibinfo{author}{M.~S. Cheung}, \bibinfo{author}{J.~H. Muelmenstaedt},
\newblock \bibinfo{title}{Potential quantum advantage for simulation of fluid
  dynamics},
\newblock \bibinfo{journal}{Physical Review Research} \bibinfo{volume}{7}
  (\bibinfo{year}{2025}) \bibinfo{pages}{013036}.
\bibitem[{Wang et~al.(2025)Wang, Meng, Zhao, and Yang}]{wang2025}
\bibinfo{author}{B.~Wang}, \bibinfo{author}{Z.~Meng},
  \bibinfo{author}{Y.~Zhao}, \bibinfo{author}{Y.~Yang},
\newblock \bibinfo{title}{Quantum lattice {B}oltzmann method for simulating
  nonlinear fluid dynamics},
\newblock \bibinfo{journal}{npj Quantum Information} \bibinfo{volume}{11}
  (\bibinfo{year}{2025}) \bibinfo{pages}{196}.
\bibitem[{Pfeffer et~al.(2025)Pfeffer, Brearley, Laizet, and
  Schumacher}]{Pfeffer2025SpectralQuantum}
\bibinfo{author}{P.~Pfeffer}, \bibinfo{author}{P.~Brearley},
  \bibinfo{author}{S.~Laizet}, \bibinfo{author}{J.~Schumacher},
\newblock \bibinfo{title}{Spectral quantum algorithm for passive scalar
  transport in shear flows},
\newblock \bibinfo{journal}{Scientific Reports} \bibinfo{volume}{15}
  (\bibinfo{year}{2025}) \bibinfo{pages}{41172}.
\bibitem[{Madelung(1927)}]{madelung1927quantum}
\bibinfo{author}{E.~Madelung},
\newblock \bibinfo{title}{Quantentheorie in hydrodynamischer {F}orm},
\newblock \bibinfo{journal}{Zeitschrift f\"ur Physik} \bibinfo{volume}{40}
  (\bibinfo{year}{1927}) \bibinfo{pages}{322--326}.
\bibitem[{Holland(1993)}]{Holland1993}
\bibinfo{author}{P.~R. Holland}, \bibinfo{title}{The Quantum Theory of Motion:
  An Account of the de Broglie-Bohm Causal Interpretation of Quantum
  Mechanics}, \bibinfo{publisher}{Cambridge University Press},
  \bibinfo{year}{1993}.
\bibitem[{Sanz and Miret-Artes(2012)}]{Sanz2012}
\bibinfo{author}{A.~S. Sanz}, \bibinfo{author}{S.~Miret-Artes},
  \bibinfo{title}{A Trajectory Description of Quantum Processes. {I}.
  {F}undamentals}, \bibinfo{publisher}{Springer}, \bibinfo{year}{2012}.
\bibitem[{Heifetz et~al.(2021)Heifetz, Maas, and Mak}]{heifetz2021zero}
\bibinfo{author}{E.~Heifetz}, \bibinfo{author}{L.~R.~M. Maas},
  \bibinfo{author}{J.~Mak},
\newblock \bibinfo{title}{Zero absolute vorticity plane {C}ouette flow as an
  hydrodynamic representation of quantum energy states under perpendicular
  magnetic field},
\newblock \bibinfo{journal}{Physics of Fluids} \bibinfo{volume}{33}
  (\bibinfo{year}{2021}) \bibinfo{pages}{127120}.
\bibitem[{Coquinot et~al.(2024)Coquinot, Becker, Netz, Bocquet, and
  Kavokine}]{coquinot2024}
\bibinfo{author}{B.~Coquinot}, \bibinfo{author}{M.~Becker},
  \bibinfo{author}{R.~R. Netz}, \bibinfo{author}{L.~Bocquet},
  \bibinfo{author}{N.~Kavokine},
\newblock \bibinfo{title}{Collective modes and quantum effects in
  two-dimensional nanofluidic channels},
\newblock \bibinfo{journal}{Faraday Discussions} \bibinfo{volume}{249}
  (\bibinfo{year}{2024}) \bibinfo{pages}{162--180}.
\bibitem[{Coquinot et~al.(2025)Coquinot, Bui, Toquer, Michaelides, Kavokine,
  Cox, and Bocquet}]{coquinot2025}
\bibinfo{author}{B.~Coquinot}, \bibinfo{author}{A.~T. Bui},
  \bibinfo{author}{D.~Toquer}, \bibinfo{author}{A.~Michaelides},
  \bibinfo{author}{N.~Kavokine}, \bibinfo{author}{S.~J. Cox},
  \bibinfo{author}{L.~Bocquet},
\newblock \bibinfo{title}{Momentum tunnelling between nanoscale liquid flows},
\newblock \bibinfo{journal}{Nature Nanotechnology} \bibinfo{volume}{20}
  (\bibinfo{year}{2025}) \bibinfo{pages}{397--403}.
\bibitem[{Sakurai and Napolitano(2020)}]{Sakurai_Napolitano_2020}
\bibinfo{author}{J.~J. Sakurai}, \bibinfo{author}{J.~Napolitano},
  \bibinfo{title}{Modern Quantum Mechanics}, \bibinfo{publisher}{Cambridge
  University Press}, \bibinfo{edition}{3rd} edition, \bibinfo{year}{2020}.
\bibitem[{Landau and Lifshitz(1987)}]{landau1987fluid}
\bibinfo{author}{L.~D. Landau}, \bibinfo{author}{E.~M. Lifshitz},
  \bibinfo{title}{Fluid Mechanics}, \bibinfo{publisher}{Elsevier},
  \bibinfo{year}{1987}.
\bibitem[{Nelson(1967)}]{nelson1967dynamical}
\bibinfo{author}{E.~Nelson}, \bibinfo{title}{Dynamical Theories of Brownian
  Motion}, \bibinfo{publisher}{Princeton University Press},
  \bibinfo{year}{1967}.
\bibitem[{Pomeau and Piasecki(2017)}]{pomeau2017langevin}
\bibinfo{author}{Y.~Pomeau}, \bibinfo{author}{J.~Piasecki},
\newblock \bibinfo{title}{The {L}angevin equation},
\newblock \bibinfo{journal}{Comptes Rendus Physique} \bibinfo{volume}{18}
  (\bibinfo{year}{2017}) \bibinfo{pages}{570--582}.
\bibitem[{Barletta et~al.(2025)Barletta, Rees, Celli, and
  Brand{\~a}o}]{barletta2025open}
\bibinfo{author}{A.~Barletta}, \bibinfo{author}{D.~A.~S. Rees},
  \bibinfo{author}{M.~Celli}, \bibinfo{author}{P.~V. Brand{\~a}o},
\newblock \bibinfo{title}{Open boundaries, anomalous diffusion and the
  {D}arcy-{B}{\'e}nard instability},
\newblock \bibinfo{journal}{Transport in Porous Media} \bibinfo{volume}{152}
  (\bibinfo{year}{2025}) \bibinfo{pages}{1--16}.
\bibitem[{Abramowitz and Stegun(1965)}]{abramowitz1965handbook}
\bibinfo{author}{M.~Abramowitz}, \bibinfo{author}{I.~Stegun},
  \bibinfo{title}{Handbook of Mathematical Functions},
  \bibinfo{publisher}{Dover Publications}, \bibinfo{year}{1965}.
\bibitem[{Gibbs(1975)}]{gibbs1975quantum}
\bibinfo{author}{R.~L. Gibbs},
\newblock \bibinfo{title}{The quantum bouncer},
\newblock \bibinfo{journal}{American Journal of Physics} \bibinfo{volume}{43}
  (\bibinfo{year}{1975}) \bibinfo{pages}{25--28}.
\bibitem[{Gea-Banacloche(1999)}]{bouncing1999}
\bibinfo{author}{J.~Gea-Banacloche},
\newblock \bibinfo{title}{A quantum bouncing ball},
\newblock \bibinfo{journal}{American Journal of Physics} \bibinfo{volume}{67}
  (\bibinfo{year}{1999}) \bibinfo{pages}{776--782}.

\end{thebibliography}

\appendix

\section{Conservation law for the probability}\label{Appendix}
We recall that the probability density $\mathcal{P}(\vec{x}, t)$ is given by $\mathcal{P} = |\psi|^2 = \psi^* \psi$.
On account of \eqref{5}, we have
\eq{app1}{
i \hbar \qty(\pdv{\psi}{t} + u_j\, \pdv{\psi}{x_j} ) = - \frac{\hbar^2}{2m} \laplacian\psi + V(\vec{x})\, \psi , \nn
i \hbar \qty(\pdv{\psi^*}{t} + u_j\, \pdv{\psi^*}{x_j} ) = \frac{\hbar^2}{2m} \laplacian\psi^* - V(\vec{x})\, \psi^* .
}
We now multiply the first equation \eqref{app1} by $\psi^*$ and the second equation \eqref{app1} by $\psi$,
\eq{app2}{
i \hbar \qty(\psi^*\,\pdv{\psi}{t} + u_j\, \psi^*\, \pdv{\psi}{x_j} ) = - \frac{\hbar^2}{2m}\, \psi^* \laplacian\psi + V(\vec{x})\, |\psi|^2 , 
\nn
i \hbar \qty(\psi\, \pdv{\psi^*}{t} + u_j\, \psi\, \pdv{\psi^*}{x_j} )  = \frac{\hbar^2}{2m}\, \psi \laplacian\psi^* - V(\vec{x})\, |\psi|^2 ,
}
or, equivalently,
\eq{app3}{
i \hbar \qty(\psi^*\,\pdv{\psi}{t} + u_j\, \psi^*\, \pdv{\psi}{x_j} ) = - \frac{\hbar^2}{2m}\, \pdv{}{x_j} \qty(\psi^* \, \pdv{\psi}{x_j})  + \frac{\hbar^2}{2m}\, |\vec{\nabla}\psi|^2 + V(\vec{x})\, |\psi|^2 , \nn
i \hbar \qty(\psi\, \pdv{\psi^*}{t} + u_j\, \psi\, \pdv{\psi^*}{x_j} ) = \frac{\hbar^2}{2m}\, \pdv{}{x_j} \qty(\psi \, \pdv{\psi^*}{x_j})  - \frac{\hbar^2}{2m}\, |\vec{\nabla}\psi|^2 - V(\vec{x})\, |\psi|^2 .
}
By adding the two equations \eqref{app3} together to eliminate the terms involving  the potential $V$ and $|\vec{\nabla}\psi|^2 = \qty(\partial\psi^*/\partial x_j) \qty(\partial\psi/\partial x_j)$, we obtain
\eq{app4}{
i \hbar \qty(\pdv{\mathcal{P}}{t} + u_j\, \pdv{\mathcal{P}}{x_j} ) = - \frac{\hbar^2}{2m} \, \pdv{}{x_j} \qty(\psi^* \, \pdv{\psi}{x_j} - \psi \, \pdv{\psi^*}{x_j}), \nn
\pdv{\mathcal{P}}{t} + u_j\, \pdv{\mathcal{P}}{x_j} = - \frac{\hbar}{2m i} \, \pdv{}{x_j} \qty(\psi^* \, \pdv{\psi}{x_j} - \psi \, \pdv{\psi^*}{x_j}) .
}
Equation \eqref{app4} yields the conservation law \eqref{8new}.
\vspace{2mm}

\end{document}